\documentclass[10pt, conference, letterpaper]{IEEEtran}
\IEEEoverridecommandlockouts
\usepackage{cite}
\usepackage{amsmath,amssymb,amsfonts,amsthm}
\usepackage{algorithm}
\usepackage{algorithmic}
\usepackage{graphicx}
\usepackage{textcomp}
\usepackage{xcolor}
\usepackage{tabularx}
\usepackage{comment}
\usepackage{url}
\def\BibTeX{{\rm B\kern-.05em{\sc i\kern-.025em b}\kern-.08em
    T\kern-.1667em\lower.7ex\hbox{E}\kern-.125emX}}

\usepackage{bm}
\newtheorem{theorem}{Theorem}
\newtheorem{corollary}{Corollary}

\newtheorem{assumption}{Assumption}
\newtheorem{definition}{Definition}

\begin{document}

\setlength{\textfloatsep}{3pt}
\setlength{\dbltextfloatsep}{5pt}
\setlength{\floatsep}{0pt}
\setlength{\dblfloatsep}{0pt}
\setlength{\intextsep}{0pt}

\setlength{\abovedisplayskip}{3pt}
\setlength{\belowdisplayskip}{2pt}
\setlength{\abovedisplayshortskip}{2pt}
\setlength{\belowdisplayshortskip}{2pt}

\title{Integrated Space-Ground Computing Networks: Capacity Limits and Throughput-Optimal Scheduling}

\author{

  \IEEEauthorblockN{
    Xingqiu He,
    Feng Wang,
    Chaoqun You,
    Xiaoyu Liu,
    Jihong Park
  }

  %
}

\maketitle

\begin{abstract}
Integrated space-ground computing networks (ISGCNs) are becoming a key infrastructure for the emerging AI era by providing seamless global computing services. To fully exploit their capability, it is essential to identify the bottleneck resources that limit the capacity of ISGCNs and understand how to approach these fundamental limits. In this paper, we develop a comprehensive model and formally define the capacity region of ISGCNs through a queue stability framework. By constructing a periodic time-expanded computing graph, we transform the stability problem into an average-flow formulation and prove the capacity region can be characterized by solving a family of linear programs. We then develop Phase-Aware Max-Weight (PAM), which jointly optimizes transmission, computation, and energy usage over each orbital period based on observed queue backlogs and battery states, without requiring prior knowledge of task arrival rates. To improve practicality, we further extend PAM to address resource-forecast errors, exponentially large link-configuration spaces, and latency introduced by coarse-grained orbital phases. We establish performance guarantees for PAM and its extensions, and quantify the capacity loss induced by conservative resource forecasts. Numerical results verify our theoretical analysis and demonstrate the effectiveness of the proposed algorithms.
\end{abstract}

\begin{IEEEkeywords}
    Satellite network, edge computing, capacity limit, online scheduling
\end{IEEEkeywords}

\section{Introduction}
Space is emerging as the third pillar of the computing continuum, complementing edge and cloud \cite{zhang2019smec,xie2020satellite,wang2023satellite,spacex2026starmind}. 
Enabled by non-terrestrial networks (NTN), these three domains can be seamlessly integrated into a unified global computing fabric, 
giving rise to the Integrated Space-Ground Computing Network (ISGCN).
ISGCNs can significantly reduce data transfers from remote areas to distant cloud centers while 
providing seamless computing services for ground users and spaceborne data sources \cite{li2022service}. 
This capability positions ISGCNs as a key infrastructure for the emerging AI era.

%
%

However, efficiently scheduling computation tasks in ISGCNs remains challenging. 
Specifically, the rapid movement of LEO satellites results in highly dynamic network topologies, 
while link capacities are tightly coupled due to limited communication capabilities~\cite{gu2026duality}. 
Moreover, LEO satellites rely on intermittent solar energy, 
which introduces additional temporal constraints on their communication and computation operations \cite{liu2024sunlight}. 
These unique characteristics make existing results for terrestrial systems insufficient for ISGCNs and raise two fundamental questions: 
\emph{What is the capacity limit of an ISGCN and how to achieve it in an online setting?}
Answering the first question enables the characterization of the capacity limit of an ISGCN and the 
identification of its bottleneck resources, providing theoretical guidance for capacity enhancement. 
Answering the second question offers insights and design principles for developing practical online scheduling algorithms.

\subsection{Related Work}
Existing studies have established architectures for space-ground edge computing \cite{zhang2019smec,xie2020satellite,li2022service}, 
and investigated task offloading among ground devices, satellites, edge servers, and clouds \cite{tang2021computation,chai2023joint}.  
Subsequent work incorporates satellite mobility and heterogeneous resources \cite{zhou2024mobility},
multihop cooperative offloading \cite{zhao2024qos}, 
and joint transmission and computation over time-varying satellite graphs \cite{guo2025realtime}.  
Energy-aware peer offloading has also been studied under dynamic workloads using Lyapunov optimization \cite{zhang2024peer}.  
More recent studies exploit predictable sunlight to reduce battery-energy consumption \cite{liu2024sunlight}, or optimize
long-term collaborative computing in multilayer LEO networks with spatiotemporal dynamics \cite{yu2025collaborative}.  
These approaches typically optimize a specific metric
for a particular architecture or task set, rather than characterize the
capacity of a general network in which task forwarding, execution,
link configurations, and satellite energy are jointly constrained.

Throughput-optimal scheduling originates from Max-Weight control for constrained multihop queueing networks \cite{tassiulas1992stability}. 
It has been extended to joint routing and resource allocation in time-varying wireless networks \cite{neely2005dynamic}, 
while Lyapunov optimization provides a general framework for stabilizing stochastic networks without prior 
knowledge of arrival rates or network-state statistics \cite{neely2010stochastic}. 
Energy-aware variants further incorporate rechargeable batteries \cite{gatzianas2010control}, 
finite-battery energy causality in offline and online transmission scheduling \cite{ozel2011transmission}, 
and utility-optimal control under stochastic energy harvesting \cite{huang2013utility}. 
However, these results are not applicable to ISGCNs due to the dynamic topology and configurable link capacities.

\subsection{Our Contributions}
In this paper, we investigate the capacity limits and throughput-optimal online scheduling of ISGCNs under a comprehensive model. 
Specifically, our model jointly captures configuration-dependent link capacities, 
heterogeneous computing resources, task-dependent data sizes, computational workloads and execution eligibility, 
and finite satellite batteries replenished by periodic solar harvesting. 
Our objective is to characterize the maximum task arrival rates that the network can 
stably support and to achieve this limit online without prior knowledge of the arrival rates. 
To facilitate practical implementation, we further address resource-forecast errors, the exponential link-configuration space, 
and the scheduling latency introduced by coarse orbital phases.

The main contributions are summarized as follows.
\begin{itemize}
    \item We formulate the capacity region of an ISGCN through queue stability under the communication, computation, and energy constraints.  
      By constructing a periodic time-expanded computing graph, we transform this stability problem into an average-flow formulation over one orbital
    period and prove that the exact capacity region can be characterized by solving a family of linear programs.

    \item We develop Phase-Aware Max-Weight (PAM) to achieve throughput-optimal online scheduling without knowing the task arrival rates.  
      To improve its practicality, we further extend PAM to accommodate resource-forecast errors, the exponential link-configuration space, 
      and the latency introduced by coarse orbital phases.

    \item We establish performance guarantees for PAM and its practical extensions. 
      Specifically, we prove that the proposed algorithms preserve the configured energy reserve and stabilize 
      all arrival rates that are supportable with positive service margins. 
      We further quantify the price of robustness and derive the throughput-delay tradeoff.

    \item We conduct extensive simulations on Walker-type LEO networks. 
      The results demonstrate the relationship between resource availability and network capacity, 
      the robustness achieved through conservative planning, and the effectiveness of the extended versions of PAM.
\end{itemize}


\section{System Model} \label{sec:system_model}

\subsection{Integrated Space-Ground Computing Network}
\begin{figure}[!t]
  \vspace{0pt}
  \centering
  \includegraphics[width=\linewidth]{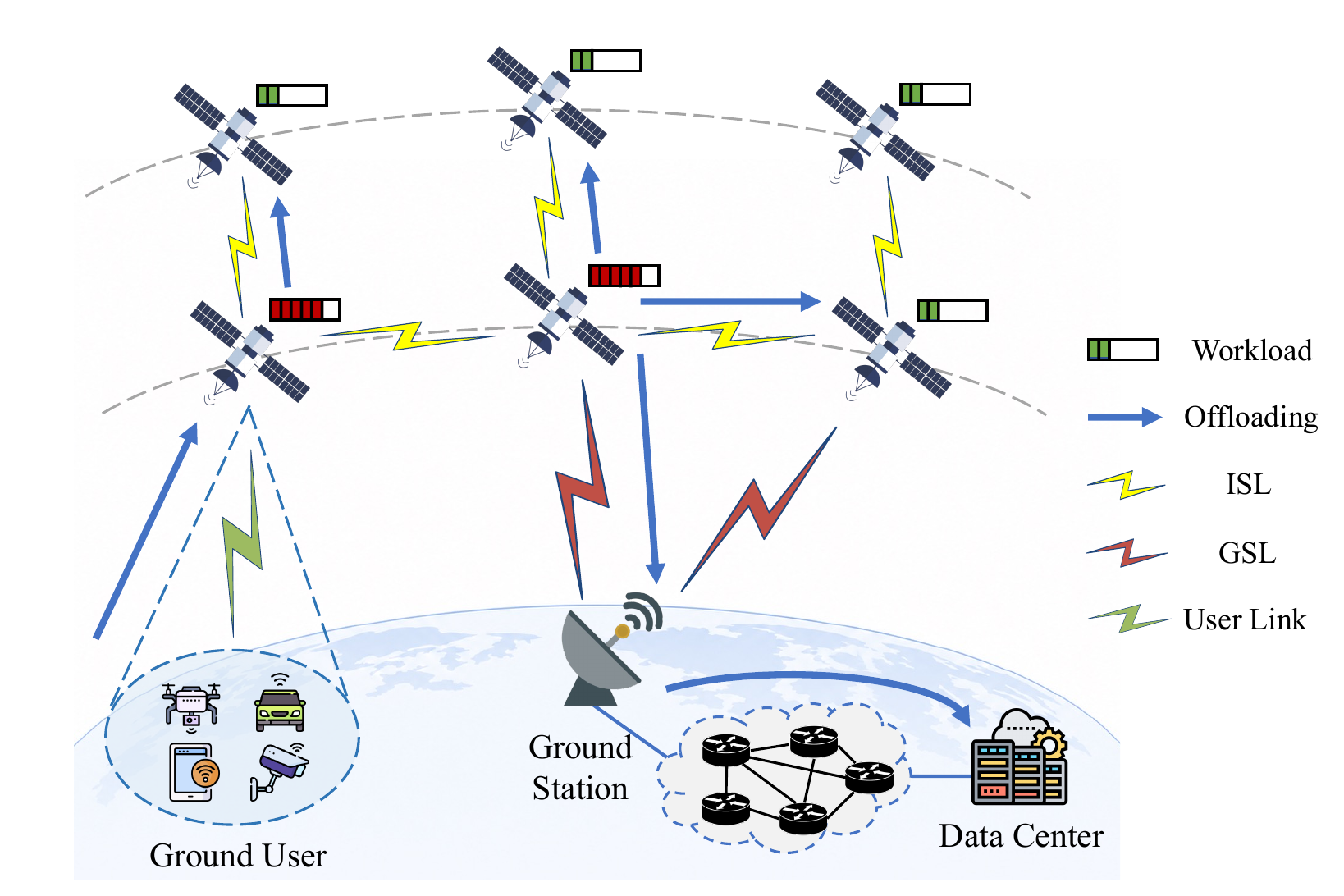}
  \caption{Illustrative example of the considered system.}
  \label{fig:system}
\end{figure}

As shown in Fig.~\ref{fig:system}, we consider an ISGCN consisting of a set $\mathcal{S}$ of computing-enabled LEO satellites, 
a set $\mathcal{G}$ of ground stations, and a set $\mathcal{D}$ of terrestrial edge or cloud data centers.  
The collection of these entities is denoted by the node set $\mathcal{V}=\mathcal{S}\cup\mathcal{G}\cup\mathcal{D}$.  
For any node $i\in \mathcal{V}$, we use $\mathcal{N}_{i}^{+}(t)$ and $\mathcal{N}_{i}^{-}(t)$ to denote its outgoing
and incoming neighbors, respectively.
The time horizon is divided into slots of equal duration $\Delta t$.  
The periodic orbital motion of satellites is discretized into $T$ phases,
with $\tau(t)\triangleq t\bmod T$ denoting the orbital phase in slot $t$.

The network in phase $\tau$ is represented by a directed graph
$\mathcal{H}_{\tau}=(\mathcal{V},\mathcal{E}_{\tau})$, where the edge set $\mathcal{E}_{\tau}$ contains
ISLs, ground-satellite links (GSLs), and terrestrial backhaul links.  
Due to the limited number of transceivers, duplexing constraints, beam-steering limitations, and inter-link interference,
the capacities of different links are generally coupled. 
To characterize these constraints, we introduce a set $\mathcal{J}_{\tau}$ of feasible link management configurations. 
For each configuration $s\in\mathcal{J}_{\tau}$, 
the corresponding effective link capacity vector is defined as $\bm C^{\tau,s}=( C_{ij}^{\tau,s}:(i,j)\in\mathcal E_\tau )$, 
where $C_{ij}^{\tau,s}$ denotes the number of bits that link $(i,j)$ can transmit under configuration $s$.

In addition to forwarding tasks, each node $i\in\mathcal V$ can also execute tasks with an average processing rate $F_i(t)$,
measured in CPU cycles per second, FLOPS, or other computational capacity metrics.
Consequently, the maximum workload that node $i$ can process in each slot is given by $F_i(t)\Delta t$.

\subsection{Computational Workloads}
The network serves a set $\mathcal{K}$ of task classes, and a class-$k$ task is described by the following 5-tuple $\bigl(s_k,d_k,I_k,O_k,W_k\bigr)$,
where $s_k, d_k \in\mathcal{V}$ are the source and destination nodes, $I_k$ and $O_k$ are the input and output sizes in bits, 
and $W_k$ is the computational demand.  
For each task class $k$, we use $\mathcal{V}_{k}^{\mathrm{cmp}}\subseteq\mathcal{V}$ to denote the set of nodes
that are eligible to execute class-$k$ tasks.  
Eligibility captures the availability of the required data, such as inference models and software dependencies,
as well as hardware compatibility.

Let $A_k(t)$ be the number of class-$k$ tasks arriving in slot $t$, 
with long-term mean $\lambda_k \triangleq \lim_{K\rightarrow\infty}\frac{1}{K} \sum_{t=0}^{K-1}\mathbb{E}[A_k(t)]$.
We assume that the arrival vectors $\bm{A}(t)=(A_k(t):k\in\mathcal{K})$ are independent and identically distributed over slots.
To characterize the system capacity, we consider a large set of independent requests and treat tasks as divisible fluid. 
In practical implementations, the scheduling decisions can be rounded to integer numbers of tasks.

\subsection{Scheduling Decisions}
Each task is associated with two processing states: state $0$ before execution and state $1$ after execution. 
Let $Q_{i,k}^{0}(t)$ and $Q_{i,k}^{1}(t)$ denote the numbers of unprocessed and processed class-$k$ 
tasks queued at node $i$ at the beginning of slot $t$, respectively. 
Let $\mu_{ij,k}^{q}(t)$ be the number of state-$q$ class-$k$ tasks transmitted over link $(i,j)$ in slot $t$, where $q\in\{0,1\}$.  
To permit time sharing (e.g., beam hopping), slot $t$ may be partitioned among feasible configurations.
Let $\theta_s(t)\geq 0$ denote the fraction of time employing configuration $s$ in slot $t$,
then we have $\sum_{s\in\mathcal J_{\tau(t)}}\theta_s(t)=1$.
The resulting transmission capacity constraint is
\begin{equation*}
    \sum_{k\in\mathcal{K}} \left(I_k\mu_{ij,k}^{0}(t)+O_k\mu_{ij,k}^{1}(t)\right)
    \leq \sum_{s\in\mathcal J_{\tau(t)}}
    \theta_s(t)C_{ij}^{\tau(t),s}.
\end{equation*}
Let $x_{i,k}(t)$ denote the number of class-$k$ tasks computed at node $i$ in slot $t$.  
The task eligibility constraint requires $x_{i,k}(t)=0$, for all $i\in\mathcal{V}\setminus\mathcal{V}_{k}^{\mathrm{cmp}}$.
The computation capacity constraint is
\begin{equation*}
    \sum_{k\in\mathcal{K}} W_k x_{i,k}(t) \leq F_i(t)\Delta t.
\end{equation*}
In addition to the capacity constraints, the scheduling decisions are also constrained by the available tasks in the queues:
\begin{gather*}
    x_{i,k}(t)+\sum_{j\in\mathcal{N}_{i}^{+}(t)} \mu_{ij,k}^{0}(t) \leq Q_{i,k}^{0}(t),\\
    \sum_{j\in\mathcal{N}_{i}^{+}(t)} \mu_{ij,k}^{1}(t) \leq Q_{i,k}^{1}(t), \quad i\neq d_k.
\end{gather*}
Since a processed task leaves the system upon reaching its destination, it cannot be transmitted out of that node.
Hence we have $\mu_{d_kj,k}^{1}(t)=0$.

\subsection{Satellite Energy Dynamics}
LEO satellites typically rely on solar energy as their primary power supply.
Let $H_i(t)$ denote the energy harvested by satellite $i$ during slot $t$, which becomes available at the beginning of slot $t+1$.
The harvested energy is stored in a battery with capacity $B_i^{\max}$. 
The energy consumed by communication and computation operations is given by
\begin{align*}
    E_i(t)={}& \sum_{k\in\mathcal{K}}\epsilon_i^{\mathrm{c}}W_kx_{i,k}(t)\\
    &+\sum_{j\in\mathcal{N}_{i}^{+}(t)}\sum_{k\in\mathcal{K}} \epsilon_{ij}^{\mathrm{t}} \left(I_k\mu_{ij,k}^{0}(t)+O_k\mu_{ij,k}^{1}(t)\right),
\end{align*}
where $\epsilon_i^{\mathrm{c}}$ is the computation energy consumption per workload unit, 
and $\epsilon_{ij}^{\mathrm{t}}$ is the transmission energy consumption per delivered bit over link $(i,j)$.  
Let $E_i^{\mathrm{base}}(t)$ denote the baseline energy consumption, including
essential spacecraft functions, as well as data reception and storage.
Let $B_i(t)$ denote the battery level at the beginning of slot $t$.
The energy causality constraint is then given by
\begin{equation*}
    E_i(t)+E_i^{\mathrm{base}}(t)\leq B_i(t),
\end{equation*}
and the battery evolves as
\begin{equation*}
    B_i(t+1)=\min\left\{B_i^{\max}, B_i(t)+H_i(t)-E_i(t)-E_i^{\mathrm{base}}(t)\right\}.
\end{equation*}

\subsection{Queue Dynamics and Capacity Region}
For notational convenience, we define $A_{i,k}(t)=A_k(t)$ if $i=s_k$ and $A_{i,k}(t)=0$ otherwise.  
For every node $i$, the unprocessed-task queue evolves as
\begin{align}
    Q_{i,k}^{0}(t+1)={}&Q_{i,k}^{0}(t)-x_{i,k}(t)
    -\sum_{j\in\mathcal{N}_{i}^{+}(t)}\mu_{ij,k}^{0}(t)
    \nonumber\\
    &+\sum_{j\in\mathcal{N}_{i}^{-}(t)}\mu_{ji,k}^{0}(t)
    +A_{i,k}(t).
    \label{eq:raw_queue}
\end{align}
For $i\neq d_k$, the processed-task queue evolves as
\begin{align*}
    Q_{i,k}^{1}(t+1)={}&Q_{i,k}^{1}(t)
    -\sum_{j\in\mathcal{N}_{i}^{+}(t)}\mu_{ij,k}^{1}(t)
    \\
    &+\sum_{j\in\mathcal{N}_{i}^{-}(t)}\mu_{ji,k}^{1}(t)
    +x_{i,k}(t).
\end{align*}
The result of a class-$k$ task will immediately depart from the system upon reaching $d_k$, 
hence we have $Q_{d_k,k}^{1}(t)\equiv 0$.

We next define the fundamental performance region studied in this paper.
For analytical convenience, 
we assume the communication, computation, and energy resources are periodic with period $T$.
Moreover, all batteries are fully charged at the beginning of the considered time horizon, 
i.e., $B_i(0)=B_i^{\max}$ for all $i\in\mathcal S$.
\begin{definition}[Capacity Region] \label{def:capacity}
The capacity region $\Lambda$ is the closure of all arrival rate vectors
$\bm{\lambda}=(\lambda_k:k\in\mathcal{K})$ for which there exists a causal
control policy satisfying the transmission, computation, queue-availability, and
energy-causality constraints such that all task queues are strongly stable, i.e.,
\begin{equation*}
    \limsup_{K\rightarrow\infty}\frac{1}{K}
    \sum_{t=0}^{K-1}\sum_{i\in\mathcal{V}}
    \sum_{k\in\mathcal{K}}\sum_{q\in\{0,1\}}
    \mathbb{E}\left[Q_{i,k}^{q}(t)\right]<\infty.
\end{equation*}
\end{definition}
In this paper, we first aim to identify the network capacity region using a periodic time-expanded computing graph. 
After that, we design online scheduling algorithms that stabilize any arrival rate within this region while respecting the limited satellite batteries.

\section{Capacity Limits} \label{sec:capacity_limits}
This section characterizes the maximum arrival rates that can be stably supported by the space-ground computing network.  
The main difficulty is that the feasibility of a task route depends jointly on its processing state, 
the orbital phase at which each operation is performed, and the available satellite energy.  
To address this difficulty, we first map one orbital period to a time-expanded computing graph.  
We then derive the corresponding resource and flow constraints and show that the resulting single-period linear program gives the exact capacity region.  
Finally, we characterize the arrival rates that remain feasible when a
prescribed energy reserve must remain at the end of each orbital period,
which provides theoretical support for the online scheduling algorithm design in Section~\ref{sec:online_scheduling}.

\subsection{Periodic Time-Expanded Computing Graph}
We consider a specific orbital period $\mathcal{T}\triangleq\{0,\ldots,T-1\}$.
For notational convenience, define $\tau^{+}\triangleq(\tau+1)\bmod T$ and $\mathcal{E}\triangleq\bigcup_{\tau\in\mathcal{T}}\mathcal{E}_{\tau}$.
The periodic time-expanded computing graph contains one copy $(i,q,\tau)$ of each physical
node $i$ for every processing state $q\in\{0,1\}$ and phase $\tau$.
Moreover, it has three types of directed arcs:
\begin{itemize}
  \item a \emph{transmission arc} from $(i,q,\tau)$ to $(j,q,\tau^{+})$ for every
    $(i,j)\in\mathcal{E}_{\tau}$, representing transmission from node $i$ to
    node $j$ during phase $\tau$;
  \item a \emph{computation arc} from $(i,0,\tau)$ to $(i,1,\tau^{+})$ if $i\in\mathcal{V}_{k}^{\mathrm{cmp}}$ for class $k$,
    representing task execution at node $i$; 
  \item a \emph{waiting arc} from $(i,q,\tau)$ to $(i,q,\tau^{+})$,
    representing a task that remains at node $i$ until the next phase.
\end{itemize}
This construction preserves the ordering of task forwarding and processing:
every operation advances the task by one phase, while computation changes its state from $0$ to $1$.  
The flows assigned to these arcs are jointly limited by communication, computation, and battery resources, as derived next.

\subsection{Per-Phase Averaged Resource Constraints}
Based on the periodic time-expanded computing graph, we next derive a
phase-indexed average-flow formulation that captures the long-term implications of the per-slot constraints introduced above.
Specifically, for every phase $\tau$, let $\bar\mu_{ij,k}^{q}(\tau)$ and $\bar x_{i,k}(\tau)$ denote the average numbers of 
transmitted and computed tasks per occurrence of phase $\tau$.
Similarly, let $\bar\theta_s(\tau)$ be the average fraction of phase $\tau$ assigned to configuration $s$.  
The corresponding per-phase average communication and computation constraints are
\begin{gather}
    \bar\theta_s(\tau)\geq0,\qquad
    \sum_{s\in\mathcal J_\tau}\bar\theta_s(\tau)=1,
    \label{eq:phase_schedule_mixture}\\
    \sum_{k\in\mathcal{K}}\left(I_k\bar\mu_{ij,k}^{0}(\tau) +O_k\bar\mu_{ij,k}^{1}(\tau)\right)
    \leq\sum_{s\in\mathcal J_\tau}
    \bar\theta_s(\tau)C_{ij}^{\tau,s},
    \label{eq:phase_link_capacity}\\
    \sum_{k\in\mathcal{K}}W_k\bar x_{i,k}(\tau) \leq F_i(\tau)\Delta t,
    \label{eq:phase_compute_capacity}
\end{gather}
for all $i,j\in\mathcal{V}$ and $\tau\in\mathcal{T}$, together with
\begin{equation}
    \bar x_{i,k}(\tau)=0, \qquad \forall i\in\mathcal{V}\setminus\mathcal{V}_{k}^{\mathrm{cmp}}.
    \label{eq:phase_compute_eligibility}
\end{equation}
The corresponding non-baseline energy consumption of satellite $i$ in phase $\tau$ is
\begin{align}
    \bar e_i(\tau)={}& \sum_{k\in\mathcal{K}}\epsilon_i^{\mathrm{c}}W_k \bar x_{i,k}(\tau) \nonumber\\ 
                     &+\sum_{j\in\mathcal{V}}\sum_{k\in\mathcal{K}} \epsilon_{ij}^{\mathrm{t}} \left(I_k\bar\mu_{ij,k}^{0}(\tau) +O_k\bar\mu_{ij,k}^{1}(\tau)\right).
    \label{eq:phase_action_energy}
\end{align}
Unlike the communication and computation constraints, energy feasibility couples consecutive phases.  
Let $b_i(\tau)$\footnote{
  We use $b_i(\tau)$, instead of $\bar{b}_i(\tau)$, to emphasize that $b_i(\tau)$ is an auxiliary variable 
  introduced to construct a feasible periodic energy cycle in the proof of Theorem~\ref{thm:capacity_region}, 
  rather than the average battery level induced by $B_i(t)$.
}
denote the reference battery level at the beginning of phase $\tau$, 
and $z_i(\tau)\geq 0$ denote the harvested energy discarded due to battery overflow. 
Then a feasible periodic energy cycle satisfies
\begin{gather}
    0\leq b_i(\tau)\leq B_i^{\max}, \label{eq:phase_battery_bounds}\\
    \bar e_i(\tau)+E_i^{\mathrm{base}}(\tau)\leq b_i(\tau), \label{eq:phase_energy_causality}\\
    b_i(\tau^{+})=b_i(\tau)+H_i(\tau)-\bar e_i(\tau)-E_i^{\mathrm{base}}(\tau)-z_i(\tau).
    \label{eq:phase_battery_cycle}
\end{gather}

\subsection{Flow Conservation and Capacity Region}
In addition to the above constraints, the average task flow also needs to satisfy the end-to-end task conservation.
Let $w_{i,k}^{q}(\tau)$ denote the average number of class-$k$ tasks on the waiting arc from $(i,q,\tau)$ to $(i,q,\tau^{+})$, 
and define $\tau^{-}\triangleq(\tau-1)\bmod T$.  
Because the arrivals are identically distributed across slots, every phase copy of source $s_k$ receives an average injection $\lambda_k$.  
The per-phase flow-conservation equations are
\begin{align}
    w_{i,k}^{0}(\tau)&+ \sum_{j\in\mathcal{V}}\bar\mu_{ij,k}^{0}(\tau) +\bar x_{i,k}(\tau)\nonumber\\
    &=w_{i,k}^{0}(\tau^{-})+ \sum_{j\in\mathcal{V}}\bar\mu_{ji,k}^{0}(\tau^{-})
      +\lambda_k\mathbf{1}_{\{i=s_k\}},
    \label{eq:phase_raw_flow_conservation}\\
    w_{i,k}^{1}(\tau)&+ \sum_{j\in\mathcal{V}}\bar\mu_{ij,k}^{1}(\tau)\nonumber\\
    =w_{i,k}^{1}&(\tau^{-})+ \sum_{j\in\mathcal{V}}\bar\mu_{ji,k}^{1}(\tau^{-})
      +\bar x_{i,k}(\tau^{-}),\quad i\neq d_k.
    \label{eq:phase_result_flow_conservation}
\end{align}
Equation~\eqref{eq:phase_raw_flow_conservation} states that an unprocessed task either waits, is transmitted, or is processed.
Equation~\eqref{eq:phase_result_flow_conservation} indicates the computation results are the input to the processed-task flow.
Summing the two equations over a complete phase cycle cancels all waiting flows and gives
\begin{align}
    &\frac{1}{T}\sum_{\tau\in\mathcal{T}}\left(
      \sum_{j\in\mathcal{V}}\left[\bar\mu_{ij,k}^{0}(\tau)-\bar\mu_{ji,k}^{0}(\tau)\right]
    +\bar x_{i,k}(\tau)\right)
    =\lambda_k\mathbf{1}_{\{i=s_k\}},
    \label{eq:raw_flow_balance}\\
    &\frac{1}{T}\sum_{\tau\in\mathcal{T}}\left(
      \sum_{j\in\mathcal{V}}\left[\bar\mu_{ij,k}^{1}(\tau)-\bar\mu_{ji,k}^{1}(\tau)\right]
    -\bar x_{i,k}(\tau)\right)
    =0,
    \label{eq:result_flow_balance}
\end{align}
where \eqref{eq:raw_flow_balance} holds for every node $i$, while
\eqref{eq:result_flow_balance} holds for $i\neq d_k$, for every class $k$.
Conversely, if \eqref{eq:raw_flow_balance}--\eqref{eq:result_flow_balance} hold,
the unlimited capacity of waiting arcs allows us to construct nonnegative cyclic waiting flows $w^q_{i,k}(\tau)$ such that 
\eqref{eq:phase_raw_flow_conservation}--\eqref{eq:phase_result_flow_conservation} are satisfied. 
Therefore, the two formulations are equivalent.
Since processed tasks leave the system when reaching their destination, we have
\begin{equation}
    \bar\mu_{d_kj,k}^{1}(\tau)=0, \qquad \forall j\in\mathcal{V},\ \forall \tau\in\mathcal{T}.
    \label{eq:no_destination_outflow}
\end{equation}

We are now ready to characterize the capacity region.  
Let $\mathcal{R}$ be the set of nonnegative arrival-rate vectors for which there exist nonnegative phase-indexed variables
$\bar{\bm\mu},\bar{\bm x},\bar{\bm\theta},\bm b,\bm z$ satisfying \eqref{eq:phase_schedule_mixture}--\eqref{eq:phase_battery_cycle} and
\eqref{eq:raw_flow_balance}--\eqref{eq:no_destination_outflow}.
The following theorem states that $\mathcal{R}$ is equivalent to the capacity region given in Definition~\ref{def:capacity}.
\begin{theorem}[Capacity Region]
\label{thm:capacity_region}
The capacity region of the periodic ISGCN is
\begin{equation*}
    \Lambda=\mathcal{R}.
\end{equation*}
Consequently, $\Lambda$ is a convex, downward-closed polytope whose boundary
can be computed by a linear program.
\end{theorem}
\begin{proof}[Proof sketch]
For necessity, consider any stabilizing policy and average its transmission,
computation, configuration, and battery decisions separately over repeated
occurrences of each orbital phase.  Boundedness and mean-rate stability imply
that a convergent subsequence of these averages satisfies
\eqref{eq:phase_schedule_mixture}--\eqref{eq:phase_battery_cycle} and
\eqref{eq:raw_flow_balance}--\eqref{eq:no_destination_outflow}; hence,
$\Lambda\subseteq\mathcal R$.  For sufficiency, any point in $\mathcal R$
provides a feasible periodic flow and a reference battery cycle.  Decomposing
the flow into source--compute--destination paths and time sharing the
configurations according to $\bar{\bm\theta}$ stabilizes every strictly
interior scaling of that point, while the reference battery cycle guarantees
energy causality.  Taking the closure gives
$\mathcal R\subseteq\Lambda$.  
Finally, the linear constraints defining $\mathcal R$ establish convexity and downward closedness.
\end{proof}

Theorem~\ref{thm:capacity_region} converts an infinite-horizon stability
question into a finite single-period linear program.  In particular, for any
nonnegative weight vector $\bm w$, a supporting point of the capacity boundary
is obtained from
\begin{equation}
    \max_{\bm\lambda,\,\bar{\bm\mu},\,\bar{\bm x},\,
    \bar{\bm\theta},\,\bm b,\,\bm z}
    \quad \sum_{k\in\mathcal{K}}w_k\lambda_k
    \quad \text{s.t. }\eqref{eq:phase_schedule_mixture}
    \text{--}\eqref{eq:phase_battery_cycle},\quad
    \eqref{eq:raw_flow_balance}\text{--}\eqref{eq:no_destination_outflow}.
    \label{eq:capacity_boundary_lp}
\end{equation}
Thus, varying $\bm w$ traces the boundary of $\Lambda$
and the dual variables of the resource constraints in problem \eqref{eq:capacity_boundary_lp} can be interpreted as 
shadow prices that quantify the local marginal gain in weighted capacity from additional resources. 

\subsection{Capacity Region with a Prescribed Energy Reserve}
The online scheduling algorithm developed in Section~\ref{sec:online_scheduling} plans over one orbital period at a time
and requires a prescribed energy reserve at the end of each period.  
To make this requirement explicit, we use $\bm B^{\mathrm{res}}=(B_i^{\mathrm{res}}:i\in\mathcal S)$
to denote the prescribed energy reserve vector, where $0\leq B_i^{\mathrm{res}}\leq B_i^{\max}$ for every $i\in\mathcal S$.
Let $\mathcal R(\bm B^{\mathrm{res}})$ represent the set of arrival-rate vectors
for which there exist nonnegative phase-indexed variables
$\bar{\bm\mu}$, $\bar{\bm x}$, $\bar{\bm\theta}$, $\bm b$, and $\bm z$
that satisfy all constraints defining $\mathcal R$ and, in addition, guarantee
$b_i(0)=B_i^{\mathrm{res}}$ for all $i\in\mathcal S$.

Although fixing an energy reserve may reduce the set of supportable arrival rates, 
considering all feasible reserve vectors recovers the original region $\mathcal R$.
Specifically, any arrival-rate vector in $\mathcal R$ admits a feasible periodic solution,
which determines a phase-$0$ battery vector.  
Setting $\bm B^{\mathrm{res}}$ to this vector makes the same solution feasible for $\mathcal R(\bm B^{\mathrm{res}})$.  
Conversely, every $\mathcal R(\bm B^{\mathrm{res}})$ is contained in $\mathcal R$.
Hence, we have
\begin{equation}
    \mathcal R =\bigcup_{\bm 0\leq\bm B^{\mathrm{res}}\leq\bm B^{\max}} \mathcal R(\bm B^{\mathrm{res}}).
    \label{eq:reserve_region_union}
\end{equation}

\section{Phase-Aware Online Scheduling} \label{sec:online_scheduling}
In this section, we develop an online scheduling algorithm that approaches the capacity limit without knowing the arrival rates.  
The main challenge is the temporal coupling of energy decisions:
a myopic scheduling algorithm may either deplete the battery before favorable future transmission or computation opportunities, 
or conserve energy unnecessarily when sufficient energy will be harvested later.

To address this challenge, we first develop a phase-aware algorithm that jointly plans transmission, 
computation, and energy usage over an entire orbital period. 
We then enhance the robustness of the resulting plan against prediction errors by adopting conservative resource bounds. 
Next, to enable practical implementation, we employ column generation to avoid enumerating exponentially many link configurations. 
Finally, we establish theoretical guarantees for the proposed algorithms and quantify the costs of approximation and robustness.

\subsection{Orbital-Period Lyapunov Formulation}
Since the arrival rates are unknown, the online scheduling algorithm cannot rely on predicted traffic loads to allocate resources.  
Instead, the current queue backlogs provide a direct measure of service demand.  
Intuitively, it is desirable to reduce the queue lengths while keeping satellite batteries sufficiently charged.
To represent these two objectives in the same framework, we define the battery deficit of satellite $i$ as
\begin{equation}
    Z_i[m]\triangleq B_i^{\max}-B_i(t_m),
    \label{eq:energy_deficit}
\end{equation}
where $t_m\triangleq mT$ denotes the beginning of the $m$-th orbital period.  
Define the Lyapunov function at period boundaries
\begin{equation*}
    L(t_m)\triangleq \frac{1}{2}\sum_{i,k,q}Q_{i,k}^{q}(t_m)^2 +\frac{\eta}{2}\sum_{i\in\mathcal S}Z_i[m]^2,
\end{equation*}
where $\eta>0$ controls the tradeoff between the two terms.
The Lyapunov function combines task congestion and battery depletion into a single measure of system pressure. 
A scheduling decision is desirable if it reduces the expected change of this measure over the next orbital period.
Define the conditional $T$-slot Lyapunov drift as
\begin{equation*}
    \Delta_T[m]\triangleq \mathbb E\!\left[ L(t_m+T)-L(t_m) \mid\bm Q(t_m),\bm B(t_m)\right].
\end{equation*}
Using the queue and battery dynamics and the boundedness of arrivals and per-slot actions, 
there exists a finite constant $C_T^{0}(\eta)$, independent of the period-boundary queue lengths and the selected plan, such that
\begin{equation}
    \Delta_T[m] \leq C_T^{0}(\eta) +T\sum_{k\in\mathcal K}\lambda_kQ_{s_k,k}^{0}(t_m) -\mathcal G_m(\bm u_m),
    \label{eq:drift}
\end{equation}
where 
\begin{align}
  \mathcal G_m&(\bm u) \triangleq\sum_{\tau\in\mathcal T}\Bigg( \sum_{i,j,k,q}D_{ij,k}^{q}[m]\mu_{ij,k}^{q}[m,\tau] \nonumber\\
    &+\sum_{i,k}D_{i,k}^{\mathrm c}[m]x_{i,k}[m,\tau] -\eta\sum_{i\in\mathcal S}Z_i[m]e_{i,m}(\tau)\Bigg), \label{eq:period_reward} \\
    &\qquad D_{ij,k}^{q}[m] \triangleq Q_{i,k}^{q}(t_m)-Q_{j,k}^{q}(t_m), \label{eq:transmission_differential}\\
    &\qquad \ D_{i,k}^{\mathrm{c}}[m] \triangleq Q_{i,k}^{0}(t_m)-Q_{i,k}^{1}(t_m), \label{eq:computation_differential}
\end{align}
and $\bm u$ denotes a candidate plan for one orbital period.
The second term in \eqref{eq:drift} is induced by exogenous arrivals and is independent of the scheduling plan.  
Therefore, minimizing the drift upper bound is equivalent to maximizing
$\mathcal G_m$.

\subsection{Phase-Aware Max-Weight}
Based on the above Lyapunov formulation, we next develop Phase-Aware Max-Weight
(PAM), which converts the queue and battery states observed at $t_m$ into a
feasible action plan for the upcoming orbital period.  The queue differentials
determine the priorities of transmission and computation, while the
period-level optimization places these actions across phases according to the
phase-dependent link capacities, computation resources, and harvested energy.
The plan also restores a prescribed energy reserve at the end of the period,
so that the same optimization can be repeated in the next period.


For any given $\bm B^{\mathrm{res}}$, we first initialize
$\bm B(0)\geq\bm B^{\mathrm{res}}$.
Let $\mathcal U_T(\bm B(t_m);\bm B^{\mathrm{res}})$ denote the set of such
plans that satisfy constraints
\eqref{eq:phase_schedule_mixture}--\eqref{eq:phase_compute_eligibility} and
\eqref{eq:no_destination_outflow}, together with the following battery
conditions.  Specifically, the planned battery trajectory
$\widehat B_{i,m}(\tau)$ starts from the observed battery and satisfies
\begin{gather}
    \widehat B_{i,m}(0)=B_i(t_m), \quad \widehat B_{i,m}(T)\geq B_i^{\mathrm{res}}, \notag \\
    0\leq \widehat B_{i,m}(\tau)\leq B_i^{\max}, \quad \tau=0,\ldots,T, \notag\\
    e_{i,m}(\tau)+E_i^{\mathrm{base}}(\tau) \leq \widehat B_{i,m}(\tau), \notag\\
    \widehat B_{i,m}(\tau+1) =\widehat B_{i,m}(\tau)+H_i(\tau)-e_{i,m}(\tau) \nonumber \\
    \qquad \qquad -E_i^{\mathrm{base}}(\tau)-z_{i,m}(\tau), \notag
\end{gather}
for every $i\in\mathcal S$, where $z_{i,m}(\tau)\geq0$ and $e_{i,m}(\tau)$ is 
the energy consumption induced by transmission and computation actions as in \eqref{eq:phase_action_energy}.
PAM selects the optimal plan by solving
\begin{equation}
    \max_{\bm u_m\in \mathcal U_T(\bm B(t_m);\bm B^{\mathrm{res}})} \quad \mathcal G_m(\bm u_m). \label{eq:pam_period_problem}
\end{equation}
Under the divisible fluid model, the scheduling decisions can take continuous values.  
Moreover, it is easy to verify the objective function and constraints are linear.
Therefore, \eqref{eq:pam_period_problem} is a linear program and can be solved efficiently.

\begin{algorithm}[t]
\caption{Phase-Aware Max-Weight (PAM)}
\label{alg:pam}
\begin{algorithmic}[1]
\STATE Configure $\bm B^{\mathrm{res}}$ and initialize
$\bm B(0)\geq\bm B^{\mathrm{res}}$.
\STATE At $t_m=mT$, observe $\bm Q(t_m)$ and $\bm B(t_m)$.
\STATE Compute the battery deficits using \eqref{eq:energy_deficit} and the
queue differentials using \eqref{eq:transmission_differential}--\eqref{eq:computation_differential}.
\STATE Solve \eqref{eq:pam_period_problem} over the next $T$ phases.
\FOR{$\tau=0,\ldots,T-1$}
\STATE Attempt the planned transmissions and computations.
\STATE If a queue is empty, only serve the available tasks.
\ENDFOR
\STATE Set $m\leftarrow m+1$ and repeat.
\end{algorithmic}
\end{algorithm}

The optimization uses the queue state only at the beginning of the period. 
Consequently, a planned action may encounter an empty queue during execution.  
In this case, PAM serves the available tasks and leaves the remaining capacity idle.  
This adjustment only removes planned transmissions or computations and therefore consumes no more energy than planned.  
By monotonicity of the battery update, $B_i(t_m+\tau)\geq\widehat B_{i,m}(\tau)$ for every phase.  
Thus PAM satisfies energy causality on every sample path, and the terminal reserve constraint implies $B_i(t_{m+1})\geq B_i^{\mathrm{res}}$.  
The reserve condition is consequently invariant across orbital periods.

\subsection{Forecast-Robust PAM} \label{subsec:robust_pam}
In PAM, periodic resources, such as link capacity and harvested energy, are assumed to be perfectly predicted. 
In practice, however, the available resources may deviate from their predicted values. 
To accommodate such uncertainty, we propose Forecast-Robust PAM (RPAM) based on more conservative forecast bounds.
At the beginning of the $m$-th orbital period, let $\widehat C_{ij,m}^{\tau,s}$, $\widehat F_{i,m}(\tau)$,
$\widehat H_{i,m}(\tau)$, and $\widehat E_{i,m}^{\mathrm{base}}(\tau)$ be the corresponding forecast values.
We assume that the deviations between the actual and forecast values are bounded.

\begin{assumption}[Bounded Forecast Errors]
\label{ass:forecast_error}
For every period index $m$, phase $\tau$, configuration $s\in\mathcal J_\tau$, and link $(i,j)\in\mathcal E_\tau$, 
the realized resources and energy consumption satisfy 
\begin{align}
 C_{ij,m}^{\tau,s}&\geq C_{ij,m}^{-,\tau,s} \triangleq[\widehat C_{ij,m}^{\tau,s} -\delta_{ij,m}^{C,\tau,s}]^{+}, \notag\\
 F_{i,m}(\tau)&\geq F_{i,m}^{-}(\tau) \triangleq[\widehat F_{i,m}(\tau)-\delta_{i,m}^{F}(\tau)]^{+}, \notag\\
 H_{i,m}(\tau)&\geq H_{i,m}^{-}(\tau) \triangleq[\widehat H_{i,m}(\tau)-\delta_{i,m}^{H}(\tau)]^{+}, \label{eq:forecast_harvest_bound}\\
 E_{i,m}^{\mathrm{base}}(\tau)&\leq E_{i,m}^{\mathrm{base},+}(\tau) \triangleq\widehat E_{i,m}^{\mathrm{base}}(\tau) {}+\delta_{i,m}^{E}(\tau). \label{eq:forecast_baseline_bound}
\end{align}
Moreover, there are phase-indexed uniform bounds $\underline C_{ij}^{\tau,s}$, $\underline F_i(\tau)$,
$\underline H_i(\tau)$, and $\overline E_i^{\mathrm{base}}(\tau)$ such that, for every $m$, we have
\begin{equation}
\begin{split}
 C_{ij,m}^{-,\tau,s}&\geq\underline C_{ij}^{\tau,s},\quad
 F_{i,m}^{-}(\tau)\geq\underline F_i(\tau),\\
 H_{i,m}^{-}(\tau)&\geq\underline H_i(\tau),\quad
 E_{i,m}^{\mathrm{base},+}(\tau)
 \leq\overline E_i^{\mathrm{base}}(\tau).
\end{split}
\label{eq:uniform_forecast_envelope}
\end{equation}
\end{assumption}

Based on these bounds, let $\mathcal U_{T,m}^{\mathrm R}
(\bm B(t_m);\bm B^{\mathrm{res}})$ be obtained from the PAM feasible set by
replacing its link and computation constraints with
\begin{gather*}
 \sum_k\left(I_k\mu_{ij,k}^{0}[m,\tau] +O_k\mu_{ij,k}^{1}[m,\tau]\right) \leq\sum_{s\in\mathcal J_\tau} \theta_s[m,\tau]C_{ij,m}^{-,\tau,s}, \\
 \sum_k W_kx_{i,k}[m,\tau] \leq F_{i,m}^{-}(\tau)\Delta t, 
\end{gather*}
and using the conservative battery evolution
\begin{align*}
  e_{i,m}(\tau)+&E_{i,m}^{\mathrm{base},+}(\tau) \leq \widehat B_{i,m}(\tau), \\
 \widehat B_{i,m}(\tau+1) &=\widehat B_{i,m}(\tau)+H_{i,m}^{-}(\tau)-e_{i,m}(\tau) \\
 &\quad-E_{i,m}^{\mathrm{base},+}(\tau)-z_{i,m}(\tau).
\end{align*}
RPAM then replaces \eqref{eq:pam_period_problem} by
\begin{equation}
 \max_{\bm u_m\in\mathcal U_{T,m}^{\mathrm R} (\bm B(t_m);\bm B^{\mathrm{res}})}\quad\mathcal G_m(\bm u_m).
 \label{eq:robust_pam_problem}
\end{equation}
For later comparison, let
$\underline{\mathcal U}_T(\bm B;\bm B^{\mathrm{res}})$ denote the same
feasible set constructed from the uniform envelopes in
\eqref{eq:uniform_forecast_envelope}.  Any uniform-envelope plan feasible from
$\bm B^{\mathrm{res}}$ remains feasible for every period-specific robust
problem whenever $\bm B(t_m)\geq\bm B^{\mathrm{res}}$.


\subsection{Scalable Column-Generation Implementation}
A key limitation of PAM is its computational complexity. 
Although \eqref{eq:pam_period_problem} and \eqref{eq:robust_pam_problem} are linear programs, the set $\mathcal J_\tau$ may contain exponentially many feasible capacity configurations. 
To avoid exhaustive enumeration, we solve the problem over a restricted configuration set $\widehat{\mathcal J}_\tau\subseteq\mathcal J_\tau$ for each phase. 
The restricted sets are initialized with the trivial idle configuration, which activates no link, 
and can be warm-started using the configurations selected in the preceding orbital period.

As summarized in Algorithm~\ref{alg:cg_pam}, the proposed method alternates between a restricted original problem and a pricing problem.  
In each iteration, we first solve the restricted original problem over $\widehat{\mathcal J}_\tau$.  
The linear programming solver returns both the primal plan and the associated dual variables.  
To use the same notation for PAM and RPAM, let $C_{ij,m}^{\mathrm p,\tau,s}$ denote $C_{ij}^{\tau,s}$ for PAM and
$C_{ij,m}^{-,\tau,s}$ for RPAM.  
In particular, let $\pi_{ij}(\tau)\geq0$ be the dual variable of the restricted link-capacity constraint
\begin{equation*}
 \sum_k\left(I_k\mu_{ij,k}^{0}[m,\tau] +O_k\mu_{ij,k}^{1}[m,\tau]\right) \leq\sum_{s\in\widehat{\mathcal J}_\tau} \theta_s[m,\tau]C_{ij,m}^{\mathrm p,\tau,s},
\end{equation*}
and let $\rho_\tau$ be the dual variable of the phase-time constraint
\begin{equation*}
 \sum_{s\in\widehat{\mathcal J}_\tau}\theta_s[m,\tau]=1.
\end{equation*}
Intuitively, $\pi_{ij}(\tau)$ measures the marginal benefit of increasing the capacity of link $(i,j)$ in phase $\tau$, 
whereas $\rho_\tau$ represents the value of the available phase time.

To find the most valuable configuration excluded from $\widehat{\mathcal J}_\tau$,
we can solve the pricing problem in each phase
\begin{equation}
    P_\tau(\bm\pi) \triangleq\max_{s\in\mathcal J_\tau} \sum_{(i,j)\in\mathcal E_\tau} \pi_{ij}(\tau)C_{ij,m}^{\mathrm p,\tau,s}.
    \label{eq:link_schedule_pricing}
\end{equation}
Specifically, the objective in \eqref{eq:link_schedule_pricing} favors configurations that provide more capacity to links with large dual prices.  
For any $s\notin\widehat{\mathcal J}_\tau$, the additional capacity benefit is $\sum_{(i,j)}\pi_{ij}(\tau)C_{ij,m}^{\mathrm p,\tau,s}$, 
while the corresponding phase-time cost is $\rho_\tau$.  
Hence, the largest potential net improvement in phase $\tau$ is $P_\tau(\bm\pi)-\rho_\tau$.  
If this value is positive, the maximizing configuration is added to $\widehat{\mathcal J}_\tau$; 
otherwise, no excluded configuration in that phase can improve the current objective.

Repeatedly adding improving configurations eventually recovers the optimal solution of the full PAM or RPAM problem. 
In practice, however, enforcing exact convergence may incur unnecessary computational overhead. 
Hence, we allow early termination once the maximum remaining improvement is bounded by a prescribed threshold $\Gamma$. 
Let $L_m$ denote the current objective value of the restricted original problem, which provides a lower bound on the full optimal value $\mathcal G_m^\star$. 
Let $\overline P_\tau$ denote an upper bound on the pricing objective returned by the solver; 
when the pricing problem is solved exactly, $\overline P_\tau=P_\tau(\bm\pi)$. 
Then, $[\overline P_\tau-\rho_\tau]^+$ bounds the improvement that excluded configurations can provide in phase $\tau$. 
Accordingly, by defining $U_m\triangleq L_m+\sum_{\tau\in\mathcal T} [\overline P_\tau-\rho_\tau]^+$, we have
\begin{equation*}
 0\leq\mathcal G_m^\star-L_m \leq U_m-L_m =\sum_{\tau\in\mathcal T}[\overline P_\tau-\rho_\tau]^+.
\end{equation*}
The iterations are terminated when this gap is at most $\Gamma$.

\begin{algorithm}[t]
\caption{Column-Generation PAM (CG-PAM/RCG-PAM)}
\label{alg:cg_pam}
\begin{algorithmic}[1]
\STATE Initialize $\widehat{\mathcal J}_\tau$ with the idle or warm-start configurations.
\REPEAT
\STATE Solve the original problem and obtain $\bm\pi$ and $\bm\rho$.
\FOR{$\tau=0,\ldots,T-1$}
\STATE Solve \eqref{eq:link_schedule_pricing} to obtain a candidate
configuration and a valid upper bound $\overline P_\tau$.
\STATE Add the candidate to $\widehat{\mathcal J}_\tau$ if its potential
improvement is positive.
\ENDFOR
\UNTIL{$\sum_{\tau\in\mathcal T}
[\overline P_\tau-\rho_\tau]^+\leq\Gamma$}
\end{algorithmic}
\end{algorithm}


\subsection{Latency Reduction}
PAM coordinates resources over the predictable orbital cycle, 
but a plan optimized based on an outdated queue state may respond slowly to newly arrived or forwarded tasks. 
Moreover, with phase-level queue updates, a task may have to wait until the next phase before proceeding to its subsequent transmission or computation step. 
These effects can introduce significant implementation delays even when sufficient resources have been reserved.

To address this issue, we propose L-PAM, which combines rolling-horizon planning with fine-grained execution. 
At the beginning of each phase, L-PAM constructs a rolling $H$-phase window from the periodic resource profile, 
solves CG-PAM using the current queue states and battery levels, and executes only the first phase of the resulting plan. 
The window then advances by one phase, and the above procedure is repeated.

Within each phase, L-PAM further divides execution into shorter mini-slots. 
A lightweight queue-aware dispatcher dynamically reallocates the planned transmission, 
computation, and action-energy budgets according to the latest queue states. 
Queue states are updated after each mini-slot, enabling successive operations of the same task to proceed without waiting for the next phase. 
All decisions remain subject to instantaneous constraints and phase resource budgets, 
thus preserving the target battery level at the end of the orbital period.

\subsection{Performance Analysis}
This subsection establishes the performance guarantees of PAM and its
variants.  We first introduce the capacity region with queue-wise service
margins and use it to establish the stability of PAM and CG-PAM.  We then
extend the analysis to forecast uncertainty and quantify the resulting price
of robustness.  Finally, we discuss throughput optimality and the
throughput--delay tradeoff.

\subsubsection{Stability of PAM and CG-PAM}
To establish stability, we first identify the arrival rates that can be supported with a positive service margin at every task queue.
For a phase-indexed scheduling plan $\bm u$, define the average service surpluses as
\begin{align*}
    \Phi_{i,k}^{0}(\bm u) &\triangleq\frac{1}{T}\sum_{\tau\in\mathcal T} \Bigg(\sum_j[\mu_{ij,k}^{0}(\tau)-\mu_{ji,k}^{0}(\tau)] +x_{i,k}(\tau)\Bigg), \\
    \Phi_{i,k}^{1}(\bm u) &\triangleq\frac{1}{T}\sum_{\tau\in\mathcal T} \Bigg(\sum_j[\mu_{ij,k}^{1}(\tau)-\mu_{ji,k}^{1}(\tau)] -x_{i,k}(\tau)\Bigg).
\end{align*}
For $\epsilon>0$, let
$\mathcal R_{\epsilon}(\bm B^{\mathrm{res}})$ be the set of nonnegative rate vectors for which there exists
$\bm u\in\mathcal U_T(\bm B^{\mathrm{res}};\bm B^{\mathrm{res}})$ satisfying
\begin{align}
    \Phi_{i,k}^{0}(\bm u) &\geq\lambda_k\mathbf 1_{\{i=s_k\}}+\epsilon, &&\forall i,k, \label{eq:strict_raw_service}\\
    \Phi_{i,k}^{1}(\bm u)&\geq\epsilon, &&\forall i\neq d_k,k. \label{eq:strict_result_service}
\end{align}
Equations~\eqref{eq:strict_raw_service} and \eqref{eq:strict_result_service} require a positive service margin at every queue, 
rather than only at the sources.  
Thus, $\mathcal R_{\epsilon}(\bm B^{\mathrm{res}})$ is the capacity region with a queue-wise service margin $\epsilon$.  

The queue-wise service margins provide the strict slack needed to make the Lyapunov drift negative when the queues become large, 
leading to the following stability result.
\begin{theorem}[Stability of PAM] \label{thm:pam_throughput}
For every $\bm\lambda\in\mathcal R_{\epsilon}(\bm B^{\mathrm{res}})$, PAM satisfies all per-slot resource and energy constraints.
Moreover, for some finite constant $C_T(\eta)$ independent of $\epsilon$,
\begin{equation}
    \limsup_{M\rightarrow\infty}\frac{1}{M} \sum_{m=0}^{M-1}\sum_{i,k,q} \mathbb E\!\left[Q_{i,k}^{q}(t_m)\right] \leq\frac{C_T(\eta)}{\epsilon}.
    \label{eq:pam_backlog_bound}
\end{equation}
\end{theorem}
\begin{proof}[Proof sketch]
Choose a comparison plan $\bm u^{\mathrm c}$ that stabilizes $\bm\lambda\in\mathcal R_{\epsilon}(\bm B^{\mathrm{res}})$.  
Whenever $\bm B(t_m)\geq\bm B^{\mathrm{res}}$, battery monotonicity ensures that this plan is feasible for the 
period-$m$ PAM problem and keeps its battery above the reserve at the end of the period.  
Comparing PAM with $\bm u^{\mathrm c}$ in the drift bound \eqref{eq:drift}, the queue-wise service margins in
\eqref{eq:strict_raw_service}--\eqref{eq:strict_result_service} contribute $-\epsilon T\sum_{i,k,q}Q_{i,k}^{q}(t_m)$.  
The energy-weighted term and bounded queue changes can be absorbed into a finite constant $T C_T(\eta)$ independent of $\epsilon$.
Hence, we have
\begin{align*}
    &\mathbb E\!\left[L(t_m+T)-L(t_m) \mid\bm Q(t_m),\bm B(t_m)\right]\\
    &\qquad\leq T C_T(\eta)-\epsilon T \sum_{i,k,q}Q_{i,k}^{q}(t_m).
\end{align*}
Telescoping this inequality proves \eqref{eq:pam_backlog_bound}.
\end{proof}

Theorem~\ref{thm:pam_throughput} shows that long-term stability can be achieved by repeatedly optimizing over only the next orbital period,
without requiring prior knowledge of the arrival rates.
Following the same argument, we can also prove the stability of CG-PAM with an extra $\Gamma / (T \epsilon)$ term added to the right-hand side of
\eqref{eq:pam_backlog_bound}.
The details are omitted due to space limitation.

\subsubsection{Forecast-Robust Stability and Price of Robustness}
For the robust policy, let $\mathcal R^{\mathrm R}(\bm B^{\mathrm{res}})$ denote the capacity region
obtained using the uniform bounds in \eqref{eq:uniform_forecast_envelope}.  
Its strict version $\mathcal R_{\epsilon}^{\mathrm R}(\bm B^{\mathrm{res}})$ is defined in the
same way as $\mathcal R_{\epsilon}(\bm B^{\mathrm{res}})$.

\begin{theorem}[Forecast-robust stability] \label{thm:robust_pam}
Suppose Assumption~\ref{ass:forecast_error} holds,
$\bm B(0)\geq\bm B^{\mathrm{res}}$, and RCG-PAM returns a feasible robust
plan satisfying
\begin{equation}
 \mathcal G_m(\widetilde{\bm u}_m)
 \geq\max_{\bm u\in\mathcal U_{T,m}^{\mathrm R}
 (\bm B(t_m);\bm B^{\mathrm{res}})}
 \mathcal G_m(\bm u)-\Gamma
 \label{eq:robust_approximation_gap}
\end{equation}
in every orbital period.  
For every $\bm\lambda\in \mathcal R_{\epsilon}^{\mathrm R}(\bm B^{\mathrm{res}})$,
the policy satisfies all constraints and strongly stabilizes task queues for every resource sequence within the forecast-error envelope.
Specifically, for a finite constant $C_T^{\mathrm R}(\eta)$ independent of $\epsilon$, $\Gamma$, and the realized sequence, we have
\begin{equation}
 \limsup_{M\rightarrow\infty}\frac{1}{M} \sum_{m=0}^{M-1}\sum_{i,k,q} \mathbb E[Q_{i,k}^{q}(t_m)] \leq\frac{C_T^{\mathrm R}(\eta)+\Gamma/T}{\epsilon}.
 \label{eq:robust_pam_backlog}
\end{equation}
\end{theorem}
\begin{proof}[Proof sketch]
Since \(\bm\lambda\in\mathcal R_{\epsilon}^{\mathrm R}(\bm B^{\mathrm{res}})\), 
there exists a plan that provides a service margin of at least \(\epsilon\) at every queue. 
By \eqref{eq:uniform_forecast_envelope}, battery monotonicity, and the inequality $\bm B(t_m)\geq\bm B^{\mathrm{res}}$, this plan is feasible for 
every period-specific robust problem.  
By utilizing \eqref{eq:robust_approximation_gap}, 
comparing RCG-PAM with this plan yields the same negative queue-drift term $-\epsilon T\sum_{i,k,q}Q_{i,k}^{q}(t_m)$ as in Theorem~\ref{thm:pam_throughput}, 
plus the bounded drift constants and $\Gamma$.  
Telescoping this inequality proves \eqref{eq:robust_pam_backlog}.  
\end{proof}


Next, we quantify the throughput loss caused by the conservative resource description.
For any given nonnegative weight vector $\bm w$, define
\begin{equation*}
 h^{0}(\bm w)\triangleq \max_{\bm\lambda\in\mathcal R(\bm B^{\mathrm{res}})} \bm w^{\mathsf T}\bm\lambda,
 \qquad h^{\mathrm R}(\bm w)\triangleq \max_{\bm\lambda\in\mathcal R^{\mathrm R}(\bm B^{\mathrm{res}})} \bm w^{\mathsf T}\bm\lambda.
\end{equation*}
Let $\pi_{ij}^{-}(\tau)$ be an optimal dual variable associated with constraint \eqref{eq:phase_link_capacity} in the linear program defining
$h^{\mathrm R}(\bm w)$, and let $\bm\gamma^{-}$ collect the optimal dual variables of the remaining resource constraints.  
Let $\bm r^{0}$ and $\bm r^{-}$ collect the computation and energy bounds used in the original and conservative capacity-region programs, respectively.

\begin{theorem}[Price of Robustness]
\label{thm:robustness_price}
If the linear program defining $h^{\mathrm R}(\bm w)$ is feasible, then
\begin{align}
0 &\leq h^{0}(\bm w)-h^{\mathrm R}(\bm w) \nonumber\\
&\leq \sum_{\tau\in\mathcal T}\max_{s\in\mathcal J_\tau} \sum_{(i,j)\in\mathcal E_\tau} \pi_{ij}^{-}(\tau) \bigl(C_{ij}^{\tau,s}-\underline C_{ij}^{\tau,s}\bigr) \nonumber\\
&\quad+
\left\langle|\bm\gamma^{-}|,|\bm r^{0}-\bm r^{-}|\right\rangle .
 \label{eq:robust_capacity_loss_bound}
\end{align}
\end{theorem}
\begin{proof}[Proof sketch]
The first inequality holds because the uniform resource bounds provide no more resources than the original resource profile, 
and hence we have $\mathcal R^{\mathrm R}(\bm B^{\mathrm{res}}) \subseteq\mathcal R(\bm B^{\mathrm{res}})$.  
For the upper bound, consider an optimal dual solution of the linear program defining $h^{\mathrm R}(\bm w)$.  
By linear programming duality, 
these dual variables can be used to bound the increase in weighted throughput when the conservative resource bounds are replaced by the original resource profile.  
The first term on the right-hand side of \eqref{eq:robust_capacity_loss_bound} bounds the increase due to additional link capacity, 
while the inner-product term bounds the increase due to computation and energy resources.  
Their sum therefore yields the upper bound in \eqref{eq:robust_capacity_loss_bound}.
\end{proof}


\subsubsection{Throughput Optimality and Delay}

Theorem~\ref{thm:pam_throughput} establishes stability for every arrival rate
in $\mathcal R_{\epsilon}(\bm B^{\mathrm{res}})$.  If every interior point of
$\mathcal R(\bm B^{\mathrm{res}})$ belongs to such a region for some
$\epsilon>0$, the theorem applies throughout the interior, yielding the
following corollary.  Thus, for a configured energy reserve, PAM
achieves the capacity region characterized by the offline problem without
prior knowledge of the arrival rates.

\begin{corollary}[Throughput Optimality] \label{cor:pam_throughput}
  If for every $\bm\lambda\in\operatorname{int}\mathcal R(\bm B^{\mathrm{res}})$, 
  there exists an $\epsilon>0$ such that $\bm\lambda\in\mathcal R_{\epsilon}(\bm B^{\mathrm{res}})$, 
  then PAM is throughput optimal for $\mathcal R(\bm B^{\mathrm{res}})$.  
  By \eqref{eq:reserve_region_union}, varying $\bm B^{\mathrm{res}}$ extends this guarantee to any $\bm\lambda\in\operatorname{int}\Lambda$ 
  that belongs to $\mathcal R_{\epsilon}(\bm B^{\mathrm{res}})$ for some $\bm B^{\mathrm{res}}$ and $\epsilon>0$.
\end{corollary}

The backlog bound in the above theorems also reveals the intrinsic throughput--delay tradeoff.  
As the queue-wise service margin $\epsilon$ approaches zero, the average backlog,
and hence the delay by Little's law, can grow as $O(1/\epsilon)$.

\section{Performance Evaluation}
\label{sec:performance_evaluation}

\subsection{Simulation Setup}
In our simulation, we consider an LEO network consisting of 48 satellites arranged in four Walker-type planes, 
20 geographically distributed ground stations, and 16 heterogeneous task classes. 
The constellation has an altitude of 550~km, an inclination of $53^\circ$, and an orbital period of 96~min. 
The default resource profile divides each orbital period into $T=96$ phases with a duration of 60~s per phase.

Position-based visibility determines the available ISLs and GSLs. 
A GSL is established only when the elevation angle exceeds $10^\circ$. 
Each satellite can simultaneously activate at most two outgoing ISLs, two incoming ISLs, and one independent GSL. 
The solar harvesting power of each satellite is sampled uniformly between 275 and 300~W during 
illuminated periods and is set to zero during eclipses. 
The baseline power consumption is sampled between 80 and 90~W. 
Table~\ref{tab:simulation_parameters} summarizes the remaining default simulation parameters.

\begin{table}[t]
\caption{Default simulation parameters.}
\label{tab:simulation_parameters}
\centering
\begin{tabular}{l c}
\hline
Parameter & Value or range \\
\hline
ISL/GSL rate & 0.2--2 Gbit/s \\
Satellite computing capacity & 100--300 GFLOP/s \\
Ground station computing capacity & 1 TFLOP/s \\
Task input size & 4--60 Mbit \\
Output/input ratio & 0.02--0.5 \\
Task workload & 0.4--8 GFLOP \\
Satellite battery capacity & 1--2 kWh \\
Minimum energy reserve & $0.5B_i^{\max}$ \\
\hline
\end{tabular}
\end{table}

For each experiment, let $\bm\lambda^{\mathrm{bd}}$ denote the boundary arrival-rate vector obtained by 
solving the offline capacity problem.
We define the mean arrival-rate vector as $\bm\lambda(\rho)=\rho\bm\lambda^{\mathrm{bd}}$, where $\rho\geq0$ is the normalized traffic load. Thus, $\rho=1$ corresponds to the offline capacity boundary, $\rho<1$ represents an arrival-rate vector inside the capacity region, and $\rho>1$ exceeds the capacity boundary.


\subsection{Numerical Results}

\begin{figure*}[!t]
\setlength{\abovecaptionskip}{0pt}
\centering
\begin{minipage}[t]{0.318\textwidth}
  \vspace{0pt}
  \centering
  \includegraphics[width=\linewidth]{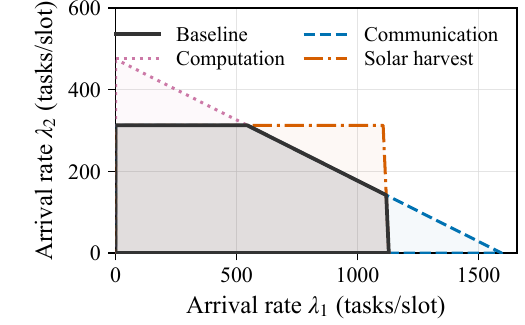}
  \caption{Capacity region under different conditions.}
  \label{fig:capacity_resource_expansion}
\end{minipage}\hfill
\begin{minipage}[t]{0.318\textwidth}
  \vspace{0pt}
  \centering
  \includegraphics[width=\linewidth]{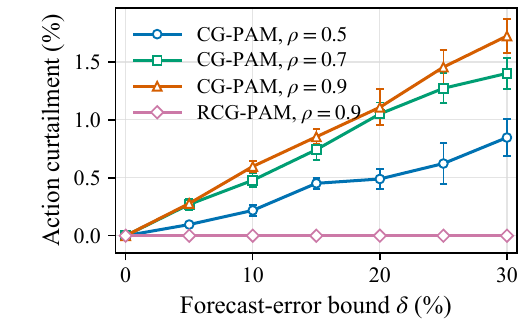}
  \caption{Action curtailment due to forecast error.}
  \label{fig:forecast_curtailment}
\end{minipage}\hfill
\begin{minipage}[t]{0.318\textwidth}
  \vspace{0pt}
  \centering
  \includegraphics[width=\linewidth]{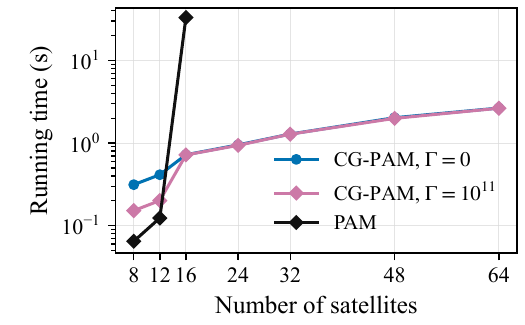}
  \caption{Per-period running time of algorithms.}
  \label{fig:solver_scaling}
\end{minipage}
\end{figure*}

Fig.~\ref{fig:capacity_resource_expansion} presents the capacity region for two task classes. 
The horizontal arrival rate $\lambda_1$ corresponds to a communication-intensive task with a 40-Mbit input and an 8-GFLOP workload, which is processed at the ground station. 
The vertical arrival rate $\lambda_2$ corresponds to a computation-intensive task with a 12-Mbit input and a 60-GFLOP workload, which is processed at the source satellite. 
We then increase the available communication resources, computing resources, and solar harvesting efficiency by 50\%. 
The resulting capacity region expands by 11.0\%, 14.6\%, and 15.9\%, respectively. 
These results are consistent with the task characteristics, 
while the significant interior expansion induced by solar energy indicates that energy becomes a bottleneck when both task classes compete for the shared battery budget.

Fig.~\ref{fig:forecast_curtailment} evaluates the robustness of CG-PAM against forecast errors. 
Each point is averaged over ten independent runs, with error bars representing 95\% confidence intervals. 
As the forecast-error bound increases from 0 to 30\%, 
more planned actions are curtailed because the realized resources become increasingly lower than their forecast values. 
At a 30\% error bound, the average curtailment ratios are $0.85\%$, $1.40\%$, and $1.72\%$ for $\rho=0.5$, $0.7$, and $0.9$, respectively. 
The larger curtailment at higher loads results from the reduced resource slack, 
although the ratio remains below 2\% throughout the experiments. 
By planning against the conservative resource bounds, 
RCG-PAM achieves zero curtailment, which is consistent with our theoretical analysis.

Fig.~\ref{fig:solver_scaling} compares the running time of PAM with that of CG-PAM as the constellation size increases.  
Specifically, PAM relies on full configuration enumeration, whose size grows from 180 configurations at $N=8$ to 269,592 at $N=16$.  
Consequently, PAM requires 33.08~s when $N=16$, whereas zero-gap CG-PAM generates only 24 configurations and finishes in 0.72~s, 
corresponding to a $45.8\times$ speedup.  
Over the wider range $N=8$--$64$, the running time of zero-gap CG-PAM increases moderately from 0.314 to 2.653~s.  
Allowing a non-zero gap $\Gamma=10^{11}$ further reduces the running time at $N=8$ and $12$, but yields little additional improvement for larger constellations.  
These results show that column generation avoids the combinatorial cost of full enumeration
while attaining the same objective value at the network sizes for which PAM can be completed.

\begin{figure}[!t]
\setlength{\abovecaptionskip}{0pt}
\centering
\begin{minipage}[t]{0.485\columnwidth}
  \vspace{0pt}
  \centering
  \includegraphics[width=\linewidth]{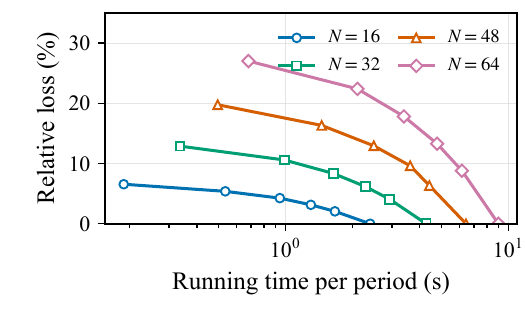}
  \caption{Runtime--accuracy tradeoff.}
  \label{fig:runtime_accuracy}
\end{minipage}\hfill
\begin{minipage}[t]{0.485\columnwidth}
  \vspace{0pt}
  \centering
  \includegraphics[width=\linewidth]{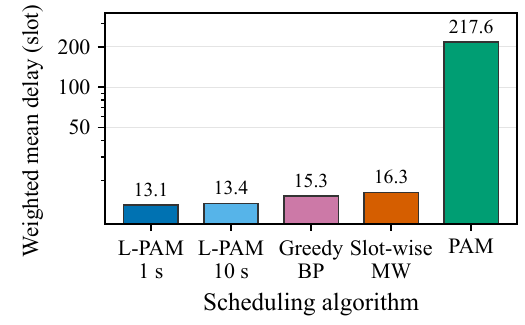}
  \caption{Weighted mean task delay.}
  \label{fig:weighted_delay}
\end{minipage}
\end{figure}

Fig.~\ref{fig:runtime_accuracy} further illustrates the runtime--accuracy tradeoff of CG-PAM, where $N$ denotes the number of satellites in the constellation.  
The horizontal axis, shown on a logarithmic scale, reports the average running time required to solve one period-level planning problem.
For each $N$, the six points correspond to column-generation iteration budgets $\{1,3,5,7,9,13\}$.
The relative loss is measured against the 13-iteration solution for the same constellation size.
As the iteration budget increases, the relative loss decreases monotonically at the cost of a longer running time.  
For $N=16$, the loss decreases from 6.56\% to zero as the running time increases from 0.188 to 2.394~s.
For $N=64$, the corresponding values change from 27.02\% to zero and from 0.681 to 9.000~s.  
With nine iterations, the losses for $N=16$, 32, 48, and 64 are 2.06\%, 4.07\%, 6.36\%, and 8.81\%, respectively.  
This result indicates that a larger constellation expands the underlying configuration space and thus
requires more iterations to achieve the same accuracy.  

Fig.~\ref{fig:weighted_delay} compares the weighted mean delay of the five scheduling schemes at $\rho=0.9$.  
L-PAM employs a four-phase lookahead with 1s or 10s mini-slots, 
while the three benchmark schemes make one scheduling decision per phase.  
The weighted mean delays of the five algorithms
are 13.12, 13.43, 15.29, 16.27, and
217.63~slots, respectively.  
In particular, 1s L-PAM reduces the delay by 19.3\% relative to Slot-wise Max-Weight~\cite{tassiulas1992stability} and by 14.2\%
relative to Greedy Backpressure~\cite{joo2009capacity}.  
However, reducing the mini-slot duration from 10~s to 1~s provides only an additional 2.3\% delay reduction, 
indicating that the remaining latency is mainly caused by waiting for feasible communication links to 
become available and for communication and computation resources to be updated in subsequent planning phases.

\section{Conclusion}
In this paper, we investigated the capacity limits and online scheduling of
ISGCNs under coupled communication, computation, and energy constraints.  By
constructing a periodic time-expanded computing graph, we characterized the
capacity region through a family of linear programs.  We then developed PAM
to approach this region without prior knowledge of task arrival rates, and
extended it with robust planning, column generation, and low-latency rolling
execution.  
Numerical results identified the resource bottlenecks shaping
the capacity boundary and demonstrated the robustness, scalability, and delay
performance of the proposed schemes.

\bibliographystyle{IEEEtran}
\bibliography{ref}

\end{document}